\documentclass[preprint,11pt]{elsarticle}
\usepackage[margin=1in]{geometry}
\usepackage{amsmath,amssymb,amsthm}
\usepackage{booktabs,array}
\usepackage{hyperref}
\newcommand{\Vir}{\mathrm{Vir}}
\newtheorem{theorem}{Theorem}
\newtheorem{proposition}{Proposition}

\begin{document}
\begin{frontmatter}
\title{Opers for the cylindrical integrals of motion}
\author{Evgueniy Vitchev\texorpdfstring{\corref{cor1}}{}}
\ead{evgueniy.vitchev@rutgers.edu}
\cortext[cor1]{Corresponding author. ORCID: \href{https://orcid.org/0009-0000-2613-454X}{0009-0000-2613-454X}}
\affiliation{organization={Independent researcher},
            city={Greater Philadelphia},
            state={Pennsylvania},
            country={USA}}

\begin{abstract}
The cylindrical boundary model --- a free boson $X$ together with an $O(N)$ vector $Y$, with $N=(t^2-25)/(t^2-1)$ generically non-integer --- carries three
one-parameter families of commuting local integrals of motion. We show that the $Y$-sector enters the computed charges only through its stress tensor, a Virasoro
algebra of central charge $N$, so that each family commutes with an explicit screening system in two bosons and, at the low weights computed, spans its commutant.
For each family we give an explicit ODE/IM linear problem: a three-term differential equation of order two, three or four, with coefficients fixed functions of
$t$ and the momenta, formally (at the level of WKB series) equivalent to a pseudo-differential operator whose symbol contains a ratio of Gamma functions. The
order-two family is the equation of Dorey, Dunning and Tateo, which is Fateev and Lukyanov's linear problem for quantum AKNS at negative values of the AKNS
parameter. The WKB charges reproduce the exact vacuum eigenvalues coefficient by coefficient --- through spin~13, 11 and 15 for the second-, third- and
fourth-order families, with the exceptions listed --- including predictions registered before the comparison data were opened. At first subleading order a
closed form of the WKB layer, which agrees with the direct WKB computation wherever both are available but is not proved in general, reproduces the ``Ward''
layer of the charges identically in the spin and in $t$. High-precision numerical solutions confirm for all three families that, at the non-resonant powers, the WKB coefficients are the
asymptotic coefficients of the spectral determinants, up to non-WKB terms from the small-$x$ region (partly identified after the fit; for the third-order family
on an energy range extended after the fit). We prove the equivalence of the three-term and Gamma forms at the spectral level, with an explicit constant, for the
second- and fourth-order families at every positive integer value of the Gamma-form parameter. Excited-state operators with apparent singularities reproduce
the level-one eigenvalues of $I_3$ and $I_5$ for all three families at two values of $t$, again including registered predictions, and at first order in the
coupling the computed charges of each family are conserved by a boundary perturbation built from its screening pair.
\end{abstract}

\begin{keyword}
ODE/IM correspondence \sep integrals of motion \sep screening operators \sep pseudo-differential operators \sep spectral determinants \sep boundary conformal field theory
\end{keyword}
\end{frontmatter}

\section{Introduction}
ODE/IM correspondences relate the vacuum eigenvalues of local integrals of motion (IM) of a two-dimensional integrable structure to the WKB expansion of the
spectral determinant of an ordinary differential operator \cite{DT-anharmonic,BLZ-spec,DDT-review,DDMST}. Where the IM arise from a free-field screening system, the
operator has in several cases been derived from the dual affine algebra \cite{FF-opers,MRV1,MRV2}. Where no such description is available, linear problems have been obtained by other means --- from a solvable limit or an ansatz --- and verified against
the eigenvalues \cite{LZ-circular,LZ-pillow,BLT-Kondo}; for the $O(N)$ spherical brane models (whose case $N=2$ is the circular brane), Lukyanov and Zamolodchikov report that for generic $N$ they were not able to
find differential equations generating the boundary overlap, while such equations exist at $N=1,2,3$ \cite{LZ-circular}.

We study the cylindrical families of IM introduced in \cite{Vitchev-families}, whose $t\to\infty$ point is the paperclip \cite{LVZ-paperclip}: a free boson $X$ and an $O(N)$ vector boson $Y$, with
$Z_2\times O(N)$ symmetry. Exact vacuum eigenvalues of the charges $I_1,I_3,I_5,\dots$ are known on three solution curves, Solutions~1, 2 and~3 (the families and their certified densities as in the earlier papers \cite{Vitchev-families,Vitchev-revisited}; the vacuum eigenvalues computed from these densities are tabulated in the verification kit), and at four special
points the corresponding opers are known (Section~\ref{sec:points}). At generic $t$ the $O(N)$ vector has non-integer rank and no local exponential screening
characterises the charges; this was the obstacle. The cylindrical families are a different system from the spherical branes: their relation to a boundary condition of an $O(N)$ model is open (Section~\ref{sec:boundary}).

\paragraph{Main results.}
\begin{enumerate}
\item The $Y$-sector enters all computed charges ($I_3,\dots,I_{11}$) only through $T_Y$, a Virasoro algebra of central charge $N$ (Section~\ref{sec:vir}). Representing it by one Coulomb-gas
boson $\phi$ turns the problem into a two-boson problem at every $t$.
\item In $(X,\phi)$ each family commutes with an explicit screening system and spans its commutant at the low weights computed (Section~\ref{sec:screen}); from the computed Cartan data we identify it, for Solution~3, with the Langlands-dual affine pair $C_2^{(1)}/D_3^{(2)}$, and for
Solutions~1 and~2 with systems of super type ($sl(2|1)^{(1)}$, and a one-even-two-odd system with finite part $osp(3|2)$).
\item Explicit opers (here, in the broad sense common in the ODE/IM literature: linear differential or pseudo-differential operators whose spectral problem yields the IM; their relation to opers in the sense of Feigin and Frenkel is open, Section~\ref{sec:screen}), with all coefficients fixed functions of $t$ and the momenta, for all
three families (Section~\ref{sec:opers}; for Solution~1 this is the known quantum AKNS linear problem \cite{FL-AKNS}), verified against the exact charges with registered hold-outs
(Section~\ref{sec:verify}).
\item A closed form of their first subleading WKB layer (agreeing with the direct WKB computation wherever both are available; not proved in general) equals the independently derived Ward layer of the charges identically in the spin and in $t$
(Theorem~\ref{thm:ward}; the final identity, given $G_1$ and the Ward ratios, is machine-checked).
\item For all three families the WKB--spectral identification is confirmed numerically, up to non-WKB terms from small $x$ that are
partly identified after the fit, for the third-order family on an energy range extended after the fit (Section~\ref{sec:num}); for the third- and fourth-order
families the equivalence of Theorem~\ref{thm:mellin} at the spectral level is checked numerically at $t=2$, and for the second- and fourth-order families it is proved at every positive integer $a$ (Theorem~\ref{thm:spectral}: Solution~1 at $t=2a+1$, Solution~3 at $t=(3a+2)/(a+2)$, which includes $t=2$) and checked numerically at six of these points; excited-state operators of all three families
reproduce the level-one eigenvalues of $I_3$, $I_5$ at two values of $t$ (Section~\ref{sec:exc}); and, at first order in the coupling, the computed charges of each family are conserved by an
explicit boundary perturbation (Section~\ref{sec:boundary}).
\end{enumerate}
Except where stated, agreement is at the level of local charges; the identification of the WKB series with the asymptotics of a genuine spectral determinant is
confirmed numerically for all three families at the values of $t$ of Section~\ref{sec:num}, and assumed elsewhere, as is customary in the ODE/IM correspondence.

\section{Setting}
We use $p^2=2(t-1)/(t+1)$, $\rho=p/2-1/p$, so that $N=1-12\rho^2$, and $k=p^2/(1-p^2)=2(t-1)/(3-t)$. The zero modes are $P_X$ and $\pi=P_\phi-\rho$ (where $\pi$ appears in an angle or a numerical constant, e.g.\ $\sqrt\pi$ or $\omega$ in Theorem~\ref{thm:spectral}, it is the number $3.14\ldots$); the
momenta $(P,Q)$ of the earlier papers satisfy $P^2=-P_X^2$, $Q^2=\rho^2-\pi^2$. The charges are local densities in $\partial^jX$ and the $O(N)$-invariant
pairs $\partial^aY\!\cdot\partial^bY$; their cylinder vacuum eigenvalues are polynomials in $(P_X,\pi)$ with coefficients rational in $t$, certified through
spin~9 on all three solutions and through spin~11--15 on dedicated profiles. A \emph{fibre} is a fixed rational value of $t$; most comparisons below are exact
at a set of fibres.

\section{The \texorpdfstring{$Y$}{Y}-sector is a Virasoro algebra of central charge \texorpdfstring{$N$}{N}}\label{sec:vir}
\begin{proposition}
For each of the three solutions, $I_3,\dots,I_{11}$ lie in the vertex subalgebra $\mathrm{Heis}_X\otimes\Vir_N$ generated by $\partial X$ and
$T_Y=\tfrac12\partial Y\!\cdot\partial Y$, modulo total derivatives, identically in $t$.
\end{proposition}
The statement was established symbolically (in $t$ for $I_3$, $I_5$; in $N$ for $I_7$, $I_9$, $I_{11}$ as certified) with a formal-$N$ operator-product engine.
Two further computations with separate code confirm it for $I_3$, $I_5$, $I_7$: a second formal-$N$ engine (cross-checked against explicit components at
$N=3,4$) at three values of $t$ for each solution, and an explicit-component randomised (probabilistic) rank test at $N=25,26$ ($N=28$ as a control; $I_7$ at $N=25$ only). $I_9$ and $I_{11}$
have not been replicated independently. An earlier finite-range result asserting that each charge requires an $O(N)$-singlet generator of its own weight had used classical rather than
vertex-algebra products and does not apply. The ambient algebra $H(N)^{O(N)}$ is the quotient $W^{\rm ev}(c=N,\lambda)$ of the universal even-spin
$W_\infty$ algebra \cite{KL-even} with $\lambda=(3N+2)/\bigl(7(N-1)(5N+22)\bigr)$ (derived from \cite{CL-trialities}: the limit $\psi\to0$ of the level parameter in
their truncation curve (A.1), at $(n,m)=\bigl((N-1)/2,N/2\bigr)$, cf.\ their (6.21)--(6.23), in the arXiv numbering; the same limit gives $c=N$); the computed charges never leave its Virasoro part.
Writing $T_Y=\tfrac12(\partial\phi)^2+\rho\,\partial^2\phi$ removes the non-integer rank from the problem.

\section{Screening systems}\label{sec:screen}
In $(X,\phi)$, with propagators normalised to $+1/(z-w)^2$, each solution admits a pair $V_\pm=\exp(\pm\kappa X+\beta\phi)$ whose screening charges commute with the IM (checked symbolically in $p$ for $I_3$, $I_5$, and
at sample fibres for $I_7$, $I_9$). Unlike the Virasoro screenings below, $V_\pm$ are not of conformal weight one (their weights are the boundary dimensions of
Section~\ref{sec:boundary}); ``screening'' refers here to the condition that the residue of $I_s(z)V_\pm(w)$ is a total derivative, which makes their charges
commute with the IM:
\begin{center}
\begin{tabular}{lccl}
\toprule
& $\beta$ & $\kappa^2$ & identification \\ \midrule
Solution 1 & $-p/2$ & $1-p^2/4$ & $sl(2|1)^{(1)}$ type; $U(1)$ coset of $N=2$, $c_{N=2}=3-12/p^2$\\
Solution 2 & $-p$ & $1-p^2$ & one even, two odd isotropic nodes; finite part $osp(3|2)$\\
Solution 3 & $1/p$ & $1/p^2$ & $D_3^{(2)}$ (with $e^{-(2/p)\phi}$)\\
Solution 3, dual & $-p$ & $p^2$ & $C_2^{(1)}$ (with $e^{p\phi}$)\\ \bottomrule
\end{tabular}
\end{center}
The Virasoro algebra $\Vir_N$ has the two screenings $e^{p\phi}$ and $e^{-(2/p)\phi}$; the Solution~3 pair closes with the second into the Cartan matrix of
$D_3^{(2)}$, its dual pair with the first into that of $C_2^{(1)}$. Together with a Virasoro screening, each pair determines the charges: at the values of $t$ tested (three to five generic fibres per solution) the
commutant modulo total derivatives is one-dimensional at weights 4, 6 and 8, spanned by $I_3,I_5,I_7$; at special
points (e.g.\ $N=1$) it is larger. For Solution~1 it also contains $X$-odd charges at odd weights; the cylindrical family is its $X$-even part. For Solutions~1 and~2 the Gram matrix of the screening vectors is $p^2$ times a fixed matrix plus an integer matrix $N_{\rm int}$
carrying exactly the fermionic sign of the braiding; for the corresponding braiding, with $x_0$ the even and $x_S$ the odd screening currents and $a_{0S}$ the corresponding Cartan entry, the relations $x_S^2=0$ and
$\mathrm{ad}(x_0)^{1-a_{0S}}x_S=0$ (ad-powers 2 and 3 for Solutions~1 and~2) hold; the further
relations of the superalgebras were not tested. The algebra names are our
identifications from the computed Cartan data; we have not located a printed table for the twisted and super cases. For Solution~1 the entry
``$U(1)$ coset of $N=2$'' refers to the central charge and the screening (Gram) data only, not to the charges: $I_3$ and $I_5$ of Solution~1 are
not the projections onto the $U(1)$ vacuum module of the charges of the quantum $N=2$ KdV hierarchies with $a=4$ and $a=-2$ (in the labelling
of \cite{LM-N2KdV}; checked at $t=2,\tfrac72,\tfrac{11}{3}$, with $t=\tfrac{13}{5}$ as a hold-out), and they do not commute with those charges (checked at $t=2,\tfrac72,\tfrac{13}{5}$). The printed linear problems attached to $C_2^{(1)}$ and $D_3^{(2)}$
\cite{DDMST,MRV2} do not reproduce the Solution~3 eigenvalues at generic $t$ (tested at spins 3, 5, 7); the relation between the operator of
Section~\ref{sec:opers} and the opers of these algebras is open.

\section{The opers}\label{sec:opers}
\paragraph{How the operators were found.} The operators were not derived from the screening systems of Section~\ref{sec:screen}; the printed linear
problems attached to the identified algebras do not reproduce Solution~3. They were found in steps, each then tested on fibres and spins not used to find it
(Section~\ref{sec:verify}). The top layer of the certified charges is reproduced by an explicit classical curve (obtained by Lagrange inversion), which
suggests the indicial structure. Guided by it, Solution~3 was found at $t=2$ in a pseudo-differential extension of the $A_{n-1}$ equations \cite{DT-SU3,DDT-SUn}, written as in \cite[(3.18)]{DDMST}, with a few
constants fixed from the lowest spins at that fibre. At $t_k=(3k+2)/(k+2)$ with positive integer $k$ the same structure holds with nothing fitted, and the
frozen exponents continue in $k$ to the Gamma ratio below. Such Gamma symbols go beyond the pseudo-differential equations of \cite{DDMST}, whose only
non-differential ingredient is a single inverse derivative, in the $D_n$ and $C_n$ equations (their (3.19) and (3.21)); their $B_n$ equation (3.20) is
differential. Solution~2 was found in the same class of Gamma symbols, with exponents read from the same curve and
two constants fixed at $t=2$; Solution~1 by identifying its charges with those of the equation of \cite{DDT-PT} (Suzuki's equation with a centrifugal term; it is the quantum AKNS linear problem of \cite{FL-AKNS}, Section~\ref{sec:opers}), through a dictionary found
from the data. The three-term differential form common to all three was found afterwards, as the Mellin preimage of the Gamma forms.

Let $\theta=x\,d/dx$ be the Euler (scaling) operator and $T=s-\theta$ its reflection shifted by $s=(n-1)/2$. Here $n$ is the effective order of the
operator (for Solution~3 at positive integer $k$, the order of the $A_{n-1}$ equation of \cite{DDMST}; in general $n$ is not an integer), and $s$ is the centre of the
indicial exponents $0,1,\dots,n-1$ of $x^n\,d^n/dx^n=\prod_{j=0}^{n-1}(\theta-j)=\prod_{j=0}^{n-1}(s-j-T)$, whose roots in $T$ are symmetric under $T\to-T$. A
factor $T^2-l^2$ thus corresponds to the pair of exponents $\theta=s\pm l$. All three operators have the form
\begin{equation}\label{eq:three}
\Bigl[P(T)-x^{c/2}\,L(T)\,x^{c/2}-E\,x^{n}\Bigr]\phi=0,\qquad c=n/b,
\end{equation}
with the exponents $l_1=n\pi/p$ in all three cases, $l_0$ as given below for Solutions~2 and~3, and, for Solution~1, $l_0^2=n^2P_X^2/(p^2a_Y)$ with $a_Y=(t-1)/(t+3)$, i.e.\
$l_0^2=(t+3)^3(t+1)P_X^2/\bigl(8(t-1)^2\bigr)$ (the sign of $l_0$ labels the two members of the doublet below), and
\begin{center}
\begin{tabular}{lccccc}
\toprule
& $P(T)$ & $L(T)$ & order & $n$ & $b$\\ \midrule
Solution 1 & $T^2-l_1^2$ & $T-l_0$ & 2 & $(t+3)/2$ & $p^2/2$\\
Solution 2 & $T(T^2-l_1^2)$ & $T^2-l_0^2$ & 3 & $2k+3$ & $p^2$\\
Solution 3 & $(T^2-l_0^2)(T^2-l_1^2)$ & $T$ & 4 & $k+4$ & $p^2$\\ \bottomrule
\end{tabular}
\end{center}
Explicitly, Solutions~2 and~3 are the linear ordinary differential equations
\begin{align}
\Bigl[T(T^2-l_1^2)-x^{c/2}(T^2-l_0^2)\,x^{c/2}-E\,x^n\Bigr]\phi&=0\qquad\text{(Solution 2, third order)},\label{eq:sol2ode}\\
\Bigl[(T^2-l_0^2)(T^2-l_1^2)-x^{c/2}\,T\,x^{c/2}-E\,x^n\Bigr]\phi&=0\qquad\text{(Solution 3, fourth order)},\label{eq:sol3ode}
\end{align}
and Solution~1 is the second-order equation $[T^2-l_1^2-x^{c/2}(T-l_0)x^{c/2}-E\,x^n]\phi=0$. Since $\deg L<\deg P$, the order is $\deg P$; the coefficients are
powers of $x$, non-integer in general. The symmetric placement of $x^{c/2}$ on both sides of $L(T)$ matters: the ordering $x^cL(T)$ already disagrees at
spin~1. The Gamma-symbol forms given below are the Mellin images of these equations (Theorem~\ref{thm:mellin}).

Here a function $F$ of $T$ acts by $F(T)\,x^\mu=F(s-\mu)\,x^\mu$, extended to other functions through the Mellin transform; we call $F$ the symbol. For polynomial $F$ this is a differential operator, and otherwise a pseudo-differential one.
Let $a=b/(1-b)$, $\sigma=n/a$, $R_a(u)=\Gamma\bigl(u+\tfrac{a+1}{2}\bigr)/\Gamma\bigl(u-\tfrac{a-1}{2}\bigr)$ and $G_a(T)=\sigma^aR_a(T/\sigma)$.
\begin{theorem}[formal Mellin equivalence]\label{thm:mellin}
Let $a$ be real and non-zero with $\sigma=n/a>0$, and let $L$ be monic, with roots $r$ counted with multiplicity. With the $E$-independent Mellin multiplier
$m(\mu)=\prod_r\sigma^{\mu/\sigma}/\Gamma\bigl((s-r)/\sigma+(1-a)/2-\mu/\sigma\bigr)$, for any $P$ the following holds. Write $\phi=\sum_\mu a_\mu x^\mu$ and $\psi=\sum_\mu c_\mu x^\mu$ with $a_\mu=m(\mu)c_\mu$. Then the Mellin recurrence of \eqref{eq:three} for $(a_\mu)$ equals
$m(\mu-n)$ times the Mellin recurrence for $(c_\mu)$ of the pseudo-differential equation $P(T)\prod_{r}G_a(T-r)\,\psi=x^n(x^{n/a}+E)\psi$ (product over the roots of $L$ with multiplicity), away from the poles of the
Gamma symbol.
\end{theorem}
The identities behind Theorem~\ref{thm:mellin} are machine-checked in Lean~4 with Mathlib v4.24.0 (the file \nolinkurl{OperMellin.lean} of the verification kit) for
real $a$, $\sigma>0$ and any number of roots of $L$. At the level of formal WKB series the local charges of the two forms coincide for any $P$, $L$ with $\deg P>\deg L$ and generic exponents
(proved by hand, with the Stirling expansion used formally). The converse direction needs $m(\mu-n)\neq0$ ($m$ itself is entire); the case $\sigma<0$ (which occurs at
some of the fibres below, e.g.\ Solution~3 at $t=\frac12,-2,\frac{11}2$, where the comparisons use the Gamma form directly) and any spectral-level statement are not
covered in general; for $\deg L=1$, monic $P$ of degree $\ge2$ without a $T^{\deg P-1}$ term, and positive integer $a$ (Solutions~1 and~3 at $t=2a+1$ and $t=(3a+2)/(a+2)$) the spectral-level statement is proved (Theorem~\ref{thm:spectral}) and checked numerically at six points, and for Solution~2 at $t=2$ it is checked numerically
(Section~\ref{sec:num}). We note the sign convention: the energy $E$ of \eqref{eq:three} appears as $+E$ in the Gamma form; below, Gamma forms are written in terms of $E_\Gamma=-E$. In general a spectral-level statement (equality of the spectral determinants up to an $E$-independent factor) needs
contour, decay and boundary-condition hypotheses; we formulate and prove it only in the case of Theorem~\ref{thm:spectral}.

\paragraph{Solution 1.} The equation of \cite{Suzuki} (whose Stokes data carry a $U_q(\widehat{gl}(2|1))$ structure) with a centrifugal term, as studied by Dorey, Dunning and Tateo \cite[(2.1)]{DDT-PT},
\begin{equation}\label{eq:suzuki}
\begin{gathered}
-\psi''+\Bigl(x^{2M}+\alpha\,x^{M-1}+\frac{l(l+1)}{x^2}\Bigr)\psi=E\psi,\\
M=\frac{t+3}{t-1},\qquad \alpha^2=4M(M+1)P_X^2,\qquad (l+\tfrac12)^2=(M+1)\pi^2.
\end{gathered}
\end{equation}
(This $M$ is specific to \eqref{eq:suzuki}: for Solution~1, $a=b/(1-b)=(t-1)/2$ and $M=1+2/a$; the three-term form of Solution~1 is the one in the table.) Because of the $\alpha$ term the cylindrical charges are the
$\alpha$-even part of the WKB charges, i.e.\ the average over the $\pm\alpha$ doublet. At the exact point ($M=-2$) the tensor product of the two members of the
doublet is an operator depending on $\alpha$ only through $\alpha^2$, whose charges are the doublet sum, i.e.\ twice the cylindrical charges.

\emph{Relation to quantum AKNS.} By the change of variables of Assis \cite[(2.2)--(2.4)]{Assis}, with $n_{\rm FL}=-2/(M+1)=-(t-1)/(t+1)$, \eqref{eq:suzuki} is
the linear problem \cite[(138)]{FL-AKNS} of Fateev and Lukyanov for the quantum AKNS integrable structure, whose WKB expansion they show to reproduce its
vacuum eigenvalues; the spectral identification with the $U_q(\widehat{sl}(2|1))$ Q-operators (Bazhanov and Tsuboi work with $sl(2|1)$, Suzuki with $gl(2|1)$) is conjectured in \cite[(4.60)]{BT-susy}, where \eqref{eq:suzuki}
appears as (4.37). The Solution~1 charges are those of quantum AKNS at this negative $n_{\rm FL}$: the certified spin-3 vacuum eigenvalue equals $I_3^{\rm vac}$ of
\cite[(95)]{FL-AKNS} exactly at all 29 tabulated fibres, with $Q_{\rm FL}=\sqrt2\,P_X$, $P_{\rm FL}=\sqrt2\,\pi$ (and with a factor $\frac1{16}$ on the
$(5n_{\rm FL}+4)$ term, which (95) omits as printed and which the general top-term formula of \cite{FL-AKNS} requires), and the top layers agree through spin 9
at three further values of $t$. What is new for Solution~1 is therefore its realisation in $X$ and the $O(N)$ vector and its place among the three
families, not the equation. At $t=3$ ($a=1$, $n=\sigma=3$, $G_1(T)=T$) the Gamma form of Solution~1 (Theorem~\ref{thm:mellin}) is a third-order
equation with potential $x^3$; after conjugation by $x^{l_0/3}$ it is the $SU(3)$-related equation \cite[(4.9)]{DDT-PT}, with the exponents $g_i$ of
\cite[(4.7)]{DDT-PT} for $l_0=3\sqrt3\,P_X$, $\alpha=\mp4\sqrt3\,P_X$, and its spectral equivalence with \eqref{eq:suzuki} at $M=3$ was obtained there from the
Bethe ansatz equations. The case $a=1$ of Theorem~\ref{thm:spectral} below gives this equivalence directly, as a relation between the Q-functions
with an explicit constant: after the change of variables $x=\mu y^{2/3}$, $\mu^6=3$, it carries the energy rescaling
$\kappa=4/(3\sqrt3)$ of \cite[(4.4)]{DDT-PT}, and in the normalisations of \cite[(2.2), (2.9), (3.5), (3.12)]{DDT-PT} it fixes
the factor $f(\alpha,l)$ of \cite[(4.4)]{DDT-PT}, which, as noted there below (4.5), the comparison of the Bethe ansatz
equations leaves undetermined:
\[
D^{(1)}(\kappa^{-1}E)=f(\alpha,l)\,D^{(+)}(E),\qquad
f(\alpha,l)=\frac{\mathrm i^{-1/2}\,3^{(\alpha+6l-5)/8}\,\Gamma\bigl(\tfrac{\alpha+2l+1}4\bigr)}{\Gamma(\tfrac12)}
\]
(principal powers, so $\mathrm i^{-1/2}=e^{-\mathrm i\pi/4}$; away from the resonances excluded by (H)). It reproduces their ratio \cite[(5.5)]{DDT-PT} and the
constant of \cite[(7.10)]{DDT-PT}. (Equation numbers refer to the arXiv versions.)

\paragraph{Solution 2.} $n=2k+3$, $a=k$, so $\sigma=n/k$; with $\tau$ the eigenvalue of $T$, the symbol is
$\sigma^{2k}\prod_\pm R_k\bigl((\tau\mp l_0)/\sigma\bigr)\,(\tau^2-l_1^2)\,\tau$, with $l_0^2=n^2P_X^2/(kp^2)$, $l_1^2=n^2\pi^2/p^2$. At positive integer $k$ the Gamma ratio is again a finite product and the
equation is a polynomial ODE of order $n=2k+3$; for example at $t=2$ ($k=2$, $s=3$):
\[
-(\theta-3)\prod_\pm\Bigl(\theta-\tfrac54\mp l_0\Bigr)\Bigl(\theta-\tfrac{19}4\mp l_0\Bigr)\bigl(\theta-3\mp l_1\bigr)\,\psi=x^7\bigl(x^{7/2}-E_\Gamma\bigr)\psi,
\qquad l_0=\tfrac{7\sqrt3}{2}P_X,\quad l_1=7\sqrt{\tfrac32}\,\pi,
\]
a seventh-order equation. The same operator is thus of order 3 in the three-term form
\eqref{eq:sol2ode} and of order $n$ in the integer-$k$ Gamma form (for Solution~3 at $t=2$, of orders 4 and 6). At $t=5/3$ its Gamma form coincides with
that of the Solution~3 operator below (both of order 5; the three-term forms, of orders 3 and 4, are different equations with the same Mellin image); this is where the two families meet. There the spin-5 kernel is two-dimensional, and the shared operator determines each family's
spin-5 charge only as a limit along that family.

\paragraph{Solution 3.} For generic $t$ ($n=k+4$, $a=k$, $w=k(s-\theta)/n$):
\begin{equation}
\Bigl[(s-\theta)^2-l_0^2\Bigr]\Bigl[(s-\theta)^2-l_1^2\Bigr]\Bigl(\tfrac nk\Bigr)^{k}\frac{\Gamma\bigl(w+\frac{k+1}{2}\bigr)}{\Gamma\bigl(w-\frac{k-1}{2}\bigr)}\,\psi
= x^n\bigl(x^{n/k}-E_\Gamma\bigr)\psi,\qquad (l_0,l_1)=n\sqrt{\tfrac{k+1}{k}}\,(P_X,\pi).
\end{equation}
At positive integer $k$ the Gamma ratio is a product of $k$ frozen exponents in arithmetic progression of step $n/k$, and the equation is the $A_{n-1}$ equation (3.18) of
\cite{DDMST}; for example at $t=2$:
$(\theta-1)(\theta-4)\prod_\pm(\theta-\tfrac52\mp l_0)(\theta-\tfrac52\mp l_1)\psi=x^6(x^3-E_\Gamma)\psi$. (For negative integer $k$ the frozen factors move to
the right-hand side.) A Gamma-function symbol of this kind may be related to the complex-order pseudo-differential operators of \cite{FRU}; we have not found it in
the ODE/IM sources we checked.

\paragraph{Second-order descriptions.} At generic $t$ no second-order operator reproduced Solutions~2 or~3 in the classes we tested. A scalar operator without
a term odd under the WKB scaling (such as the $\alpha$ term above) reduces, by a moment argument, to the pillow operator plus a potential, a class excluded at
finitely many fibres; the class of Solution~1 (with the $\alpha$ term, $M=(t+3)/(t-1)$ and a dictionary linear in the squared momenta, or for Solution~3 with a momentum-rotated
dictionary) fails for both at the fibres tested; and Solution~3 is
not a Mellin image of a tensor product of two second-order equations with a common right side except at $k=-2$: the leading coefficient of the compatibility condition is proportional to $k^7(k+2)(k+4)$, independent of the exponents, and at $k=-4$
an exact analysis still gives no solution.

\section{Verification}\label{sec:verify}
Every comparison below is exact (rational arithmetic) and coefficient by coefficient; normalisation is fixed only by the top coefficient of each spin. A prediction is \emph{registered} when the SHA-256 hash of the file containing it was recorded, with a timestamp, before the comparison was run;
the data are \emph{unseen} when, in addition, nobody had opened them at that time (the tables existed; they had been computed and archived earlier).
Registration times are self-recorded, not third-party timestamps; the earliest public commitment is the hash file of release v1.2.1 of the
repository of the verification kit (2026-10-02T03:24:23Z); registrations made after it are covered by later releases, at the latest by the cited release v1.2.8. The kit's \nolinkurl{opers-2026-10/predictions/INDEX.md} lists the registrations made through 2026-10-05; the later ones are in its directories \nolinkurl{exc4/}, \nolinkurl{num3/} and \nolinkurl{proof3/} under \nolinkurl{opers-2026-10/tree/results/lab/large_n/}.
\begin{center}
\small
\begin{tabular}{l>{\raggedright\arraybackslash}p{7.2cm}>{\raggedright\arraybackslash}p{5.6cm}}
\toprule
& tested & hold-out\\ \midrule
Solution 1 & spins 3--9 at 19 fibres (the dictionary was found from these data); 5--13 at 6 fibres & spins 11, 13 at 6 fibres, data unseen before prediction\\
Solution 2 & spins 1--11 at $t=\frac94$ (the spin-11 cells are the hold-outs at right); also at $t=2,\frac73,\frac{11}5,\frac53$ with the cells listed below; spins 1--9 at the exact point $t=\frac13$ and at
12 further fibres with $-\frac{598}{99}\le k\le8$ ($t=4,7$ with the cells listed below) & spin 11 registered by hash (table opened at $t=2$ only, so the data are unseen except at $t=2$): matches at $t=2,\frac{11}5,\frac94,\frac53$; at $\frac73$ it is an exceptional cell\\
Solution 3 & spins 1--13 at 13 fibres ($t=2,\frac73,\frac94,\frac{11}5,\frac52,\frac{13}5,\frac{21}{11},\frac32,\frac75,4,\frac{11}2,\frac12,-2$), both sides of $t=3$
& spin 15 at 9 fibres, data unseen by anyone before prediction; spins 11, 13 registered by hash at several fibres (tables already open)\\ \bottomrule
\end{tabular}
\end{center}
Exceptional cells. At the following cells of the tested fibres, where a spin is a multiple of $n$ (see Section~\ref{sec:nz}), the operator's coefficient vanishes: Solution~3 at $t=\frac{11}5$ (spin 7) and
$\frac75$ (spin 9); Solution~2 at $t=2$ (spin 7), $\frac73$ (spin $11=n$), $\frac{11}5$ (spin $9=n$) and $\frac53$ (spin 5). Where tested, the limit along the family reproduces the certified
charge; at $t=\frac73$, spin 11, the certified charge is non-zero and the limit was not computed, and at $t=\frac{11}5$, spin 9, the limit was not computed either. At $t=\frac{11}5$ the Solution~2 top spin-3 coefficient vanishes at the fibre (a zero
of the top layer), so that match is a limit taken after the fact. For Solution~2 at $n<0$ a further kind of cell occurs: at $t=4$ (spin 9) and $t=7$ (spins 3, 9), $\nu$ is a negative integer and $k\nu$ a positive integer; the
operator's coefficient evaluates to zero while the certified charge and the top-symbol coefficient do not. This is an evaluation artefact at
coincident poles: the term-by-term evaluation drops pairs of infinite Gamma factors. At the four fibres $t_0+1/N$, $N=25,50,100,200$, the normalised coefficient equals the
certified charge at that fibre exactly, and the differences from the certified charge at $t_0$ are consistent with convergence like $1/N$. This is evidence that the charge at these cells is the limit along the family;
the removability has not been proved symbolically. For Solution~1 at spin 7, $t=4$ and spin 9, $t=\frac32$ the common continued-Beta factor of the unnormalised WKB coefficient vanishes
($B(-\frac32,-\frac52)=B(-\frac12,-\frac72)=0$), so the raw coefficient is zero; the top-normalised polynomials extend finitely and equal the certified charges
(checked exactly, all 15 and 21 coefficients, with an independent engine). The registered Solution~1 predictions did not include these two cells. A few constants of the Solution~3 and Solution~2 operators were fixed at
$t=2$ from low spins when the operators were found (for Solution~2, two constants from spins 1--3), so those cells are not independent checks; all other comparisons are without fitted parameters. Each prediction compared against a fibre shifted by
$1/100$ fails on almost all coefficients. All computations were re-run from their archived scripts in a separate session that worked only from the archives (for the Solution~3 excited states, the comparisons and the closed
form, not the solution of the two-point system; for the numerical Q-functions of Section~\ref{sec:num}, the fits and controls, not the high-precision
integrations); Solution~1's spin-5 charge was re-derived identically in $t$ by an
independent engine, and Solutions~2, 3 at a fresh fibre.

Let us write the vacuum eigenvalue of $I_{2K-1}$ in the momenta of the earlier papers as a polynomial in $(P^2,Q^2)$. Its top layer has total degree $K$; the
\emph{loss-one layer} consists of the monomials of degree $K-1$, and we describe it by the ratios $R_a$ of the coefficient of $P^{2a}Q^{2(K-1-a)}$ to that of
$P^{2a}Q^{2(K-a)}$. Independently of any operator, these ratios follow from Ward identities satisfied by the charges; we use them in the form computed and
archived in the verification kit.
For Gamma-symbol operators the first subleading WKB order has a closed form $G_1$, derived from the WKB recursion; it agrees with the direct WKB computation of the
operators at every fibre and spin where both are available, but is not proved in general.
We specify both operands of the following theorem explicitly. Put
\[
 A=\frac{t-1}{2},\qquad k=\frac{2(t-1)}{3-t},\qquad
 \nu=\frac{2K-1}{n},\qquad D_z=z\frac{d}{dz},
\]
with $n$ and $\sigma=n/a$ as in Section~\ref{sec:opers} and $\nu$ as in Section~\ref{sec:nz}. The parameter $a$ of
Section~\ref{sec:opers} is $A$ for Solution~1 and $k$ for Solutions~2 and~3 (we write $A$, since here $a$ is the index of $R_a$),
so $\sigma=n/A$, respectively $\sigma=n/k$. Here $z$ is a formal coefficient variable, and the exponents $l_0,l_1$ of
Section~\ref{sec:opers} are treated as formal variables. The data defining $G_1$ are
\begin{equation}\label{eq:ward-g1-data}
\begin{array}{c|c|c|c}
 \text{Solution}&n&\Phi(z)&\mathcal B(z)\\ \hline
 1&A+2&(1-l_0z)^A(1-l_1^2z^2)
 &-\dfrac{\sigma^2 A(A^2-1)}{24(1-l_0z)^2}\\[6pt]
 2&2k+3&(1-l_0^2z^2)^k(1-l_1^2z^2)
 &-\dfrac{\sigma^2k(k^2-1)}{24}
   \left(\dfrac{1}{(1-l_0z)^2}+\dfrac{1}{(1+l_0z)^2}\right)\\[6pt]
 3&k+4&(1-l_0^2z^2)(1-l_1^2z^2)
 &-\dfrac{\sigma^2k(k^2-1)}{24}
\end{array}
\end{equation}
Writing $L_1=D_z\log\Phi$ and $L_2=D_zL_1$, the top and loss-one
polynomials supplied by this rule are, respectively,
\begin{align}
 \mathcal T_K&=[z^{2K}]\Phi(z)^\nu,\nonumber\\
 \mathcal U_K&=[z^{2K-2}]\Phi(z)^\nu
 \left\{\frac{\nu n(n+\sigma)}{24}
 \left[(n-1)-\nu\bigl(nL_1-L_2-L_1^2\bigr)\right]
       +\nu\mathcal B(z)\right\}.
 \label{eq:ward-g1-coeff}
\end{align}
All powers here are expanded at $z=0$ by the formal binomial rule, with
constant term $1$; no analytic branch choice is involved.
Set
\[
 c_{aK}=[l_0^{2a}l_1^{2(K-a)}]\mathcal T_K,\qquad
 u_{aK}=[l_0^{2a}l_1^{2(K-1-a)}]\mathcal U_K,\qquad
 C_Y=\frac{n^2(t+1)}{2(t-1)},\quad \rho^2=\frac{2}{t^2-1}.
\]
The conversion to $(P^2,Q^2)$, through the dictionary $P^2=-P_X^2$, $Q^2=\rho^2-\pi^2$ of the setting, uses
$l_0^2=-C_XP^2$, $l_1^2=C_Y(\rho^2-Q^2)$, where the nonzero
$C_X$ cancels from the ratio. Thus the operand denoted by $G_1$ in the theorem is
\begin{equation}\label{eq:ward-g1-ratio}
 R_a^{G_1}=-\frac{u_{aK}}{C_Yc_{aK}}-(K-a)\rho^2.
\end{equation}
In particular the last term is part of the definition: it is the loss-one
contribution of the shifted top polynomial, rather than a term of
$\mathcal U_K$ itself.

The Ward operands can be written compactly by setting $\bar a=K-a$ and
\begin{align*}
 d_2&=2a(3-t)+\bar a(1-3t)+2(t+1),&
 d_3&=2a(t-3)+4\bar a+t-7,\\
 h_1&=2\bar a(t^2-1)-4a(t+1)-(t^2+11),
\end{align*}
\begin{align*}
 h_2={}&-6a^2(t-3)^2(t+1)-16a\bar a(t-3)(t^2-1)
       +a(t-3)(5t^2+6t+97)\\
      &-4\bar a^2(t^2-1)(3t-1)
       +2\bar a(5t^3+9t^2+67t-33)
       -2(t+1)(t^2+4t+43),\\
 h_3={}&4(t^2-1)\bigl(a^2+(t-3)a\bar a+\bar a^2\bigr)
       -2a(t^3-4t^2+11t-32)\\
      &+2\bar a(t^3-6t^2-t-18)-(t^3-5t^2+11t-79).
\end{align*}
Then
\begin{equation}\label{eq:ward-explicit-ratios}
 R_{a,1}^{\mathrm{Ward}}=\frac{\bar a\,h_1}{6(t^2-1)},\qquad
 R_{a,2}^{\mathrm{Ward}}=\frac{\bar a\,h_2}{24(t^2-1)d_2},\qquad
 R_{a,3}^{\mathrm{Ward}}=\frac{\bar a\,h_3}{6(t^2-1)d_3}.
\end{equation}

For clarity, one sufficient (not minimal) explicit exceptional set for
each fixed integer $K\geq1$ and $0\leq a<K$ is the union of the following:
the chart points
$\{-3,-1,1\}$ for Solution~1,
$\{-5,-1,1,3\}$ for Solution~2, or
$\{-1,1,3,5\}$ for Solution~3;
the zeros of $c_{aK}c_{KK}$; and, for Solutions~2 and~3 respectively,
the zeros of $d_2$ and $d_3$.
The coefficients needed to specify this set are the explicit finite products
\begin{equation}\label{eq:ward-top-coefficients}
 c_{aK}=
 \begin{cases}
 (-1)^{K-a}\binom{A\nu}{2a}\binom{\nu}{K-a},&\text{Solution }1,\\
 (-1)^K\binom{k\nu}{a}\binom{\nu}{K-a},&\text{Solution }2,\\
 (-1)^K\binom{\nu}{a}\binom{\nu}{K-a},&\text{Solution }3,
 \end{cases}
 \qquad \binom{x}{m}=\frac{\prod_{r=0}^{m-1}(x-r)}{m!}.
\end{equation}
Here $c_{KK}$ also excludes a zero in the common $P^{2K}$ normalisation.
This description gives a finite set for each $(a,K)$; removable limits at
excluded points are not asserted by the theorem.

These are the operands archived in the verification kit,
release v1.2.8 (commit \texttt{016118d},
\url{https://doi.org/10.5281/zenodo.23956243}). Relative to its
\nolinkurl{opers-2026-10/} directory, the files under
\nolinkurl{tree/results/lab/large_n/proof1/} are:
\nolinkurl{fable_g1_lib.py}, function \texttt{charge}, for
\eqref{eq:ward-g1-coeff};
\nolinkurl{p3_g1_ward.py}, functions \texttt{solution\_data},
\texttt{terms}, \texttt{family\_coeff}, and \texttt{g1\_ratio}, for
\eqref{eq:ward-g1-ratio}; and
\nolinkurl{codex_sol1_projection_loss1.json},
\nolinkurl{codex_sol2_projection_loss1.json}, and
\nolinkurl{codex_sol3_projection_loss1.json}, field
\texttt{projection\_over\_c\_a}, for
\eqref{eq:ward-explicit-ratios}. The rational cancellation is checked in
\nolinkurl{lean/WardLossOne.lean}.
\begin{theorem}[Ward layer]\label{thm:ward}
For each solution, the ratios $R_a$ given by $G_1$ for the corresponding operator equal the Ward-derived ratios identically in $(a,K,t)$, for every $K$, every
$0\le a<K$ and every rational $t$ outside an explicit degenerate set, finite for each $(a,K)$ (it depends on $a$ and $K$, e.g.\ through the vanishing of the top coefficient).
\end{theorem}
\noindent\emph{Sketch.} Each term of the WKB prediction is a coefficient $[z^N]$ of a product of factors $(1-\epsilon z)^{\gamma}$ times a monomial; pairing the
exponents $\pm\epsilon$ gives factors $(1-l^2z^2)^{\gamma'}$, so each coefficient is a finite binomial sum with integer offsets from the top layer and the ratio is
rational in $(a,K,t)$. The difference with the Ward ratios then cancels identically, for each of the three solutions. Given $G_1$ and the archived Ward ratios, the theorem is
machine-checked in Lean (\nolinkurl{WardLossOne.lean}); the expansion of $G_1$ into binomial sums was checked against an independent implementation at 72
exact points, and neither $G_1$'s derivation nor the Ward derivation is machine-checked.

\subsection{Numerical spectral check}\label{sec:num}
Digit counts in this section are agreement digits $d=-\log_{10}|c_{\rm fit}/c_{\rm pred}-1|$. A window-robust error estimate $\epsilon$ (the largest
spread over shifted fit windows, two basis truncations and, where archived, 60- against 120-digit data; the evidence table of the verification kit)
gives error digits $e=-\log_{10}(\epsilon/|c_{\rm fit}|)$, typically 5--12 below $d$: at spin 1 (first momentum point) $(d,e)=(42,31)$ for the
second-order operator, $(24,14)$ and $(21,17)$ for the fourth-order one at $t=2,\frac94$, and $(25,19)$ for the third-order one at $t=2$. No fitted coefficient that has a prediction differs from it by more than $10\epsilon$.
Of the 167 fitted coefficients, 117 have a prediction and 50 do not; 49 have $e<0$ ($\epsilon$ exceeds their size): 40 of them are predicted to
vanish (to round-off) and are compatible with zero, and the other nine, three predicted and six free high-order coefficients, are not determined by the fits.
For \eqref{eq:suzuki} at $t=2$ ($M=5$) and three momentum points we computed the spectral determinant $D(E)=W[y,\psi_+]$ (the Wronskian of the solution $y\sim x^{-(M+\alpha)/2}e^{-x^{M+1}/(M+1)}$ subdominant at
$+\infty$ and the regular solution $\psi_+=x^{l+1}(1+\dots)$) by high-precision integration (the exact $M=1$
case reproduced to 52 digits; zeros of $D$ equal to shooting eigenvalues) and fitted the large-$e$ expansion of $\log D(-e)$ in powers of $e$ with no WKB
input. The fitted coefficients of all powers of $e$ in the fit except the logarithmic term agree with the WKB coefficients to 21--52 digits, except the coefficient of
$e^{-(M+1)/2}$. $\log D$ also contains, at every $M$, a non-WKB term $\alpha\,\mathcal M(M+1)\,e^{-(M+1)/2}$ (identified after the fit, and derived to first order in $\alpha$) from the small-$x$ Bessel region, with $\mathcal M(s)=\Gamma(\frac s2)\Gamma(\frac s2+l+\frac12)\Gamma(\frac12-\frac s2)/
\bigl(4\sqrt\pi\,\Gamma(\frac32+l-\frac s2)\bigr)$;
at integer $M$ it falls on a power already present in the WKB series, whose WKB coefficient is then discontinuous in $M$ for $\alpha\neq0$; with the $M\to5$ limit of the WKB coefficient plus this term the extracted coefficient is matched to about 27 digits. At $M=51/10$ the coefficient of the
extra term, predicted before the fit was printed, is confirmed to 12 digits. The $\pm\alpha$ average of every extracted coefficient equals the $\alpha$-even WKB
coefficient (the anomalous one to about 27 digits), so $F_{\rm even}=\frac12(\log D_++\log D_-)$, the average of the logarithms over the doublet, has no anomalous coefficient among the
tested powers, consistent with the cylindrical charges being the doublet average. ($F_{\rm even}$ is half the logarithm of the product $D_+D_-$, not the
logarithm of a single entire determinant.) The coefficient of the logarithmic term was fitted but not compared.

For the fourth-order equation \eqref{eq:sol3ode} (Solution~3) at $t=2$ (three momentum points) and $t=\frac94$ (two), we computed the Q-functions $Q_j(E)$: the
coefficients of the solution subdominant at $+\infty$, normalised to unit leading coefficient ($y\sim x^{\beta}e^{S(x)}(1+o(1))$ with no constant term in
$S$; at $t=2$, $y\sim x^{-2}e^{-x^3/3}$), on the Frobenius basis $x^{\theta_j}(1+\dots)$ at $x=0$, $\theta_j=s\pm l_0,\,s\pm l_1$. Two controls: the same
solver reproduces the second-order results above, and at $E=0$ the $Q_j$ equal their exact Meijer-$G$ values to 55--57 digits. At the non-resonant WKB powers all four $Q_j$ have the same
coefficients, and these equal the WKB charges. In addition $\log Q_j$ contains a family of non-WKB terms $E^{-m(k+1)/k}$, $m\ge1$, from the
small-$x$ region, with coefficients depending on $j$. At $t=2$ this family meets WKB powers at poles of a Gamma factor and produces terms $E^{p}\log E$. The coefficient of the leading one, $E^{-3/2}\log E$, was
predicted before the data were computed and agrees to 16--17 digits for all twelve $Q_j$ (about 8 digits after allowing for changes of fit window and basis); the next, $E^{-9/2}\log E$, is not determined by the fits (its fitted value changes by more than its size when the fit window is changed);
with these terms the WKB coefficients agree to 6--32 digits
(23 digits at spin 1). The finite coefficients at the resonant power $E^{-3/2}$ depend on $j$ (their averages over each pair $s\pm l_0$, $s\pm l_1$ agree) and have not
been identified with a renormalised WKB charge. At $t=\frac94$ the agreement (spin 1 to 21 digits, spin 3 to 14, spin 5 to 8) required two further members of the family, identified
after the fit; the registered fit with one such term fell short, and the registered prediction that these terms are odd under $l\to-l$ is refuted. A wrong exponent
or the ordering $x^cT$ destroys the agreement.

At $t=2$ we also solved the sixth-order Gamma-form equation of Solution~3 separately (with the same solver). Its Q-functions satisfy $Q^{(4)}_j(E)/Q^{(6)}_j(-E)=C_j$, with constants
$C_j$ given exactly by the values at $E=0$, to about 56 digits for $-20\le E\le500$, at two momentum points and for all four $j$: a numerical check of Theorem~\ref{thm:mellin} at the
spectral level, with the sign convention $E_\Gamma=-E$. The zeros of one Q-function near $E=-18.67$ and $-118.29$ agree with an outward-Wronskian eigenvalue
computation to the bisection tolerance.

For the third-order equation \eqref{eq:sol2ode} (Solution~2) at $t=2$ and $t=\frac94$ (two momentum points each) we computed the three Q-functions on the
Frobenius basis $x^{\theta_j}(1+\dots)$, $\theta_j=s,\,s\pm l_1$, with the same solver (controls: an archived fourth-order point reproduced to $5\cdot10^{-59}$, and
the exact Meijer-$G$ values at $E=0$ to 54--56 digits). The fit basis contains the non-WKB family $E^{-m(k+1)/k}$ as registered before the computation, and the
comparison has no free parameters. At the WKB powers all three $\log Q_j$ have the WKB coefficients: at $t=2$ to about 34, 25, 18 and 12 digits at grade 0 and
spins 1, 3, 5, and at $t=\frac94$ to 32, 23, 16 and 11 (spin 7 to 6); the fitted coefficients of powers absent from the WKB series are below
$6\cdot10^{-8}$ and $3\cdot10^{-5}$ respectively. These figures use energies up to $E=10^9$: the registered range $10^3\le E\le10^7$ turned out to be limited
by truncation of the fit, and on it spin 5 reached only 1.6--3.5 digits, short of its registered threshold everywhere, and spin 3 reached 6--8.5 digits, meeting its threshold of 7 for five of the six Q-functions at $t=2$ but for none at $t=\frac94$; the extension, with the fit bases
unchanged, was decided after the fit. At $t=2$ the non-WKB family meets the WKB series at $E^{-3}$ (spin 7), where the coefficient is not a test; a term
$E^{-3}\log E$ there was predicted before the data to have coefficient zero, and the fits leave it undetermined. Solving also the seventh-order Gamma form
of Solution~2 at $t=2$, whose four extra exponents are zeros of the Mellin multiplier, we find $Q^{(3)}_j(E)/Q^{(7)}_j(-E)=C_j$ with $C_j$ given exactly by the
values at $E=0$, for $-20\le E\le500$ at both momentum points and all three $j$, to at least 36 digits (typically 55): a numerical check of
Theorem~\ref{thm:mellin} at the spectral level for Solution~2, which we do not prove.

\begin{theorem}[spectral equivalence]\label{thm:spectral}
Let $a$ be a positive integer, $\sigma=n/a>0$, $L(T)=T-r$ and $P(T)=T^d+O(T^{d-2})$ with $d\ge2$ in \eqref{eq:three} (monic, without a $T^{d-1}$ term, as every $P$ of the table; $\deg L=1$ excludes Solution~2); this covers Solution~3 at $t=(3a+2)/(a+2)$ ($r=0$, $d=4$) and
Solution~1 at $t=2a+1$ ($r=l_0$, $d=2$). Put $c=\sigma(a+1)$, $D=d+a$, $q_O=c/(d-1)$, $q_\Gamma=c/D$, $g=(s-r)/\sigma+(1-a)/2$, so that the multiplier of
Theorem~\ref{thm:mellin} is $m(\nu)=\sigma^{\nu/\sigma}/\Gamma(g-\nu/\sigma)$. Assume that the dynamical exponents $\theta_j$ (the roots of $P(s-\theta)$) have no
resonances: \textbf{(H)} $\theta_i-\theta_j\notin\sigma\mathbb Z$ for $i\ne j$, and $\theta_j\notin\sigma g+\sigma\mathbb Z$ (the frozen lattice of the Gamma form).
Let $Q^O_j$ and $Q^\Gamma_j$ be the Q-functions of \eqref{eq:three} and of its Gamma form $P(T)G_a(T-r)\psi=x^n(x^\sigma-E_\Gamma)\psi$ on the Frobenius bases
$x^{\theta_j}(1+\dots)$, with the subdominant solutions normalised as $y_O\sim x^{\beta_O}e^{-x^{q_O}/q_O}$ and $y_\Gamma\sim x^{\beta_\Gamma}e^{-x^{q_\Gamma}/q_\Gamma}$,
$\beta_O=s-\frac c2+\frac r{d-1}$, $\beta_\Gamma=s-\frac{(D-1)q_\Gamma}2-\frac{ar}D$, and with $Q^\Gamma_j$ evaluated at $E_\Gamma=-E$. Then, for every $E\in\mathbb C$,
\[
Q^O_j(E)=\frac{m(\theta_j)}{\omega}\,Q^\Gamma_j(-E),\qquad \omega=\sigma^{g-1/2}\sqrt{\frac{d+a}{2\pi(d-1)}} .
\]
\end{theorem}
For Solution~3, $\omega=\sigma^{s/\sigma-a/2}\sqrt{(a+4)/(6\pi)}$; for Solution~1, $\omega=\sigma^{(s-l_0)/\sigma-a/2}\sqrt{(a+2)/(2\pi)}$, which depends on the
momentum through $\sigma^{-l_0/\sigma}$. At $t=2$ (Solution~3, $a=2$, $n=6$, $\sigma=3$, $g=\frac13$) the theorem reads $Q^{(4)}_j(E)=(m(\theta_j)/\omega)\,Q^{(6)}_j(-E)$ with
$m(\nu)=3^{\nu/3}/\Gamma(\frac13-\frac\nu3)$, $\omega=3^{-1/6}\pi^{-1/2}$, and the normalisations $y_4\sim x^{-2}e^{-x^3/3}$, $y_6\sim x^{-5/4}e^{-\frac23x^{3/2}}$ of
Section~\ref{sec:num}; (H) is then $\theta_i-\theta_j\notin3\mathbb Z$, $\theta_j\notin1+3\mathbb Z$.

\noindent\emph{Proof.} \ref{app:proof3}. An explicit Hankel-type kernel $K$ intertwines the two operators ($\mathcal L_OK=x^nKx^{-n}\mathcal L_\Gamma$). It maps the
Frobenius solutions of the Gamma form termwise with the multiplier $m$, annihilates the $a$ frozen ones, and maps the normalised subdominant solution $y_\Gamma$ to $\omega\,y_O$, with $\omega$
obtained by Laplace's method on a saddle of the phase $v-v^p/p$, $p=(a+1)/(d+a)<1$. The proof quotes only the classical existence theorem for asymptotic solutions in sectors. At $t=2$ its algebraic steps (the recurrences of $m$, and Lemma~2 and Proposition~A.1 of \ref{app:proof3} in their form on coefficient functions, the zeros of $m$ and the non-vanishing of the indicial polynomial under the no-resonance assumption, there in the stronger form $\theta_i-\theta_j\notin\mathbb Z$) are machine-checked in Lean (\nolinkurl{Theorem3Intertwining.lean}, \nolinkurl{Theorem3FrozenLattice.lean}); for general $a$ the algebraic identities are checked by exact computation, not in Lean: the shift relations of $m$ symbolically in $a$, the saddle identities symbolically, the frozen lattice at $a=1,\dots,8$, the exponents $\beta_O$, $\beta_\Gamma$ at $a=1,\dots,6$ for both solutions, and the intertwining on monomials at the six points of the numerical checks (symbolically in the exponent, the momenta and $E$); and the analytic steps are not machine-checked. At $t=2$ the formula agrees with the numerical
Q-functions above to about $10^{-56}$, and $1/\omega=3^{1/6}\sqrt\pi$ with the constant extracted from them to all 30 printed digits (the closed form of $\omega$ at $t=2$ was derived after that constant had been computed; the general closed form was registered before any of the computations below). At $E=0$ both Q-functions are Meijer-$G$ connection coefficients, and the theorem at $E=0$ also follows exactly from Gauss's multiplication formula: the $a$ frozen Gamma factors of the Gamma form together with one factor of the ODE form a complete Gauss product.

We checked the theorem numerically at five further points, each at the two momentum points $(l_0,l_1)=(\frac13,\frac35)$, $(\frac9{10},\frac15)$: Solution~3 at
$a=3$ ($t=\frac{11}5$; orders 4 and 7) and Solution~1 at $a=3$ ($t=7$; orders 2 and 5), where nothing is special, and Solution~3 at $a=1$ ($t=\frac53$, where Solutions~2
and~3 meet), Solution~1 at $a=1$ ($t=3$, the case of \cite{DDT-PT}) and Solution~1 at $a=2$ ($t=5$, $N=0$). At
$E\in\{-20,-5,0,1,7,37,100,500\}$ and 70 digits, the relation holds with the closed-form $\omega$ to about $10^{-56}$ or better at every point, energy and $j$ (to better
than $10^{-64}$ except at $E=0$ for Solution~1, between about $10^{-56}$ and $10^{-61}$, where the loss is in the ODE solver: the comparison with the exact Meijer-$G$ values
deviates by the same amount), and a repeat at 140 digits at $E=37$ agrees to about $10^{-133}$; multiplying $\omega$ by $\frac87$, or interchanging the multipliers $m(\theta_j)$ between exponents, destroys the agreement at every point.

\subsection{Spins that are multiples of \texorpdfstring{$n$}{n}}\label{sec:nz} Let the spin be $2K-1$ and $\nu=(2K-1)/n$. At the top layer the WKB coefficient contains the
$z^{2K}$ coefficient of $S(z)^\nu$, where $S$ is the top symbol: $S=(1-l_0^2z^2)(1-l_1^2z^2)$ for Solution~3, $(1-l_1^2z^2)(1-l_0^2z^2)^k$ for Solution~2 and
$(1-l_1^2z^2)(1-l_0z)^a$ for Solution~1. For Solution~3 this coefficient vanishes when $\nu$ is a non-negative integer \emph{and} $K>2\nu$; integrality of $\nu$ alone is
not sufficient (at $t=7$, $n=1$, the spin-1 and spin-3 coefficients are non-zero). For Solutions~2 and~1 it vanishes when $\nu$ and $k\nu$ (respectively $a\nu$) are
non-negative integers, the degree condition then being automatic; $\nu$ integral alone is again not sufficient (Solution~2 at $k=\frac34$, spin 9). (For Solution~2 with $\nu$ a negative integer, see the cells at $t=4,7$ in Section~\ref{sec:verify}; they are not of this kind.) Where these
conditions hold for Solution~3 (and at the Solution~2 cells listed), a Beta-function prefactor common to both forms of the
operator has a pole that cancels this zero; the coefficient is finite along the family, and at the points tested (Solution~3: $t=\frac{11}5,\frac53,\frac75,\frac{17}7$; Solution~2:
$t=\frac53$) its limit is the certified charge (exact evaluation at two step sizes showing convergence of order $h$; a limit demonstration, not an identity). (At the Solution~1 cells of Section~\ref{sec:verify} the Beta factor
vanishes instead.) For Solution~3 these points coincide with the diagonal rank-drop locus of the
charges. The top-layer law (all coefficients vanish iff $\nu$ is a non-negative integer $i$ with $K>2i$; at $\nu=i$ exactly $\min(K+1,2(K-i))$ of them vanish if $K\ge i$, and none if $K<i$) is
machine-checked in Lean (\nolinkurl{OperTop.lean}); the vanishing of the certified Solution~3 charges on this locus is proved, by exact symbolic computation from the Ward-derived laws of these layers, at the first, second and
third subleading layers. On the jump tower $t_i=(2i+3)/(2i+1)$, for $i=1,\dots,6$, the spin-$(4i+1)$ kernel is two-dimensional (spins 5, 9, \dots,
25); the additional class has vacuum eigenvalue $\prod_{j=-i}^{i}(P_X+\pi-jp)(P_X-\pi-jp)$, $p^2=1/(i+1)$, of weight $4i+2$. This is the fusion-product
law found earlier in the study of the jumping loci of these families (\cite{Vitchev-jumping}; the law is stated here in full): with $q=2i+2$ it reads
$-\prod_{m=-i}^{i}\Lambda\bigl(P+\mathrm{i}m\sqrt{2/q}\bigr)$, $\Lambda(P)=P^2-Q^2+(q-1)^2/(2q)$, with the eigenvalue normalised by its top-degree part. It was fitted
at $i=1,2$ (certified tables) and predicted before computation and confirmed at $i=3,\dots,6$ (exact fast-path kernel records, archived, at $i=3,\dots,6$; at $i=3,4$ the two-dimensional kernels also certified by separate exact computations). For $i=1,2$ it is, at density
level, the product $W_UW_W$ of weight-$(2i+1)$ Coulomb-gas primaries built from $U$ and $W=(\phi\pm X)/\sqrt2$ separately (not elements of the Virasoro
algebras of $U$ and $W$); its eigenvalue is given up to normalisation, and at $i=1$ the eigenvalue match is automatic.

\section{The known points}\label{sec:points}
\begin{itemize}
\item \emph{Anchor} $t=3$ ($k\to\infty$): after an exact rescaling, the Solution~3 operator tends coefficientwise to the oscillator equation with its indicial quadratic replaced by the product of the two
oscillators' quadratics; through level 3 (checked symbolically) its terminating solutions lie exactly at the union of the two $c=-2$ oscillator spectra; a proof at all levels is not given. It is not the least common
left multiple of the two oscillator operators. At $c=-2$, the free-fermion point, the radial oscillator is the ODE/IM linear problem of the quantum KdV
vacuum \cite{BLZ-spec}, and Masoero and Ruzza prove the correspondence complete there, in the sense of Bazhanov, Lukyanov and Zamolodchikov: every solution of
the Bethe equations coincides with the spectrum of a rational extension of the harmonic oscillator \cite{MR-freefermion}.
\item $N=0$ (Solution~3 at $t=5$, $k\to-4$; Solution~2 at $t=-5$, $k\to-\frac32$): a double-scaling limit at a double root of the characteristic polynomial of the
leading symbol gives, coefficientwise, the log-radial Kondo operator \cite{BLT-Kondo,LZ-circular} with exponent $\eta^2=2(P_X^2+\pi^2-\rho^2)$. The other
exponential branches drop out of this coefficientwise limit; their decoupling is not otherwise proved.
\item \emph{Paperclip} $t\to\infty$ \cite{LVZ-paperclip}: Solution~1 becomes the oscillator at $E-\alpha$, isospectral with one member of the rotated $c=-2$ pair (the two $c=-2$ problems with momenta
$(l_0\mp l_1)/2$); the
Solution~3 member is a formal Mellin-multiplier image of the tensor product of two Coulomb problems with the rotated momenta (an identity of the Mellin
recurrences; contour conditions are not proved).
\item \emph{Exact point} (Solution~1 at $t=-\frac13$, $M=-2$; Solution~2 at $t=\frac13$, $k=-\frac12$, $n=2$): the charges agree with the pillow operator
\cite{LZ-pillow}, but no local change of variables or gauge relates \eqref{eq:suzuki} to it, and no map built from Mellin multipliers, power maps and power
gauges (which preserve the number of recurrence terms and their shift pattern) relates any of the pillow's finite recurrences --- five, four or, after the gauge
$(1-s^2)^h$, three terms --- to our operators (these two and the doublet tensor product); nor does an exponential gauge of positive power. Not tested:
exponential gauges of negative power, maps depending on the energy or the WKB parameter, and the pillow tensored with a general second-order factor.
\end{itemize}

\section{Excited states}\label{sec:exc}
\paragraph{Solution 1.} Adding $m$ apparent singularities in the $\xi=x^{M+1}$ plane to \eqref{eq:suzuki},
\[
-\psi''+\Bigl[x^{2M}+\alpha x^{M-1}+\frac{l(l+1)}{x^2}-2\,\partial_x^2\sum_{j=1}^{m}\log(x^{M+1}-z_j)\Bigr]\psi=E\psi,
\]
with trivial monodromy at each point, adapts the higher-level ansatz of Bazhanov, Lukyanov and Zamolodchikov \cite{BLZ-higher} (see also \cite{MR-higher}) to level $m$; we test it at $m=1$ (two fibres) and $m=2$ (one point). At level one the condition is $2Mz^2+\alpha(M-1)z-2(l+\frac12)^2+(M-1)^2/2=0$; its two roots reproduce,
symbolically in the momenta, the characteristic polynomial of the exact level-one singlet block of $I_3$ (a post-hoc comparison) and, as a registered
prediction, that of $I_5$, at $t=2$ and $\frac94$. At level two (one momentum point at $t=2$, not registered in advance) the two-point system gives an irreducible quintic for
the $I_3$ eigenvalue, equal to the quintic factor of the $6\times6$ level-two block: five is the number of level-two states of two bosons, and the sixth
state is the level-shift state, whose eigenvalue is the vacuum one at $\pi^2\to\pi^2+4$.
\paragraph{Solution 2.} In the variable $\xi=x^c/c$, with $\vartheta=\xi\,d/d\xi$, the third-order equation takes the normal form
$\vartheta(\vartheta^2-\hat B)+\xi\bigl((\vartheta+\tfrac12)^2-\hat A\bigr)-E\,\xi^b$ (after division by $-c^3$; this $E$ is $-c^{b-3}$ times the energy of \eqref{eq:sol2ode}), with $\hat A=(1-b)P_X^2$, $\hat B=b\pi^2$ (checked against the certified vacuum $I_1$, $I_3$,
$I_5$). With the formal adjoint taken relative to $d\xi/\xi$ (so $\vartheta^\dagger=-\vartheta$) and a fixed branch of $\xi^b$, the class is covariant under the map $L\mapsto-L^\dagger(-\xi)$, the formal adjoint composed with $\xi\to-\xi$, accompanied by $E\to-e^{\mathrm{i}\pi b}E$; we call this the symmetry. Two apparent singularities at
$\xi=\pm z$ with local exponents $\{-1,1,3\}$ and no logarithms give the level-one states: $z^2=U$ is a root of
\begin{gather*}
c_7U^2+c_5U+c_3=0,\\
c_7=-16(b-3)(b-1)\bigl((1+b)^2-4\hat A\bigr),\qquad c_3=-b^2\bigl((2-b)^2-4\hat B\bigr)\bigl((2b-1)^2-4\hat B\bigr)^2,
\end{gather*}
with $c_5$ given in the verification kit (file \nolinkurl{tree/results/lab/large_n/exc3/s_closed_sol2.json}); the two roots are the two level-one singlet states, which are exactly the solutions of the free two-point system
(six at the tested point $t=2$, $(\hat A,\hat B)=(\frac14,\frac19)$) invariant under the symmetry. The $I_3$ block (post hoc) and, as a prediction registered before the data were computed, the $I_5$
block agree exactly at $t=2$ and $\frac94$. As for Solution~3 below, one apparent singularity gives only half a level. On three loci, identified after the fact, $\hat A=(1+b)^2/4$, $\hat B=(1-b/2)^2$ or $\hat B=(b-\frac12)^2$ (each at otherwise generic $b$ and momenta), one state is lost and becomes the vacuum operator at a shifted exponent, a level-one
singular vector (checked on the data).

\paragraph{Solution 3.} In the three-term form ($\xi=x^c$ up to scale, $\vartheta=\xi\,d/d\xi$), add two apparent singularities at $\xi=z_1,z_2$ with local exponents
$\{-1,1,2,4\}$ and no logarithms. The no-logarithm conditions form a zero-dimensional system (14 solutions at generic momenta); the two level-one states are
exactly its solutions invariant under the formal adjoint composed with $\xi\to-\xi$. These have $z_2=-z_1=:-z$, and on them the even-spin charges vanish. They are explicit: with $b=k/(k+1)$ and $A=bP_X^2$, $B=b\pi^2$ the squared exponents at
$\xi=0$, the parameter $u$, defined by $z=\frac{u}{16}\bigl(u^2-8(A+B)+4b^2-8b+8\bigr)$, satisfies
\[
(3b-4)u^4-8(b-2)(2A+2B+b^2-2)u^2-16b\bigl((b-2)^2-4A\bigr)\bigl((b-2)^2-4B\bigr)=0,
\]
whose two roots in $u^2$ are the two level-one singlet states. The $I_3$ block (post hoc) and, as a prediction registered before the data were computed, the $I_5$ block agree exactly at
$t=2$ and $9/4$. Where one exponent equals $\pm(1-b/2)$ a root is $u=0$: the singularities merge at $\xi=0$ and the operator becomes the vacuum one with that exponent
replaced by $1+b/2$, a level-one singular vector (checked on the data). One apparent singularity gives only half a level. For the Feigin--Frenkel--Hernandez opers of twisted type
trivial-monodromy conditions have no non-trivial solutions \cite{MR-twisted}; we have not related our scalar operator to an FFH connection and make no claim either
way. The remaining solutions of the two-point system are not identified.

\emph{Level two and the half-level rule.} Two statements were registered before the computations. First, at an apparent
singularity with the standard exponent set the no-logarithm condition linear in $E$ fixes the residue of the subleading
$\vartheta$-coefficient, and with it the shift of $I_1$: one point is a full level for the second-order operator of Solution~1 and half a level for
the third- and fourth-order ones, as observed above. In the sixth-order Gamma form of Solution~3 at $t=2$ (one momentum point) the one-point system
has exactly two solutions, both with the predicted residue and with $I_1$ raised by half a level. Second, four apparent singularities of the same type,
in two pairs exchanged by the symmetry, give the level-two states of Solution~3: at every point tested the system is zero-dimensional with five
solutions up to relabelling, all at level two, and their $I_3$ eigenvalues are the roots of an irreducible quintic. At one momentum point at $t=2$
(post hoc) the quintic equals the quintic factor of the $6\times6$ level-two singlet block of the exact $I_3$, whose remaining factor is the level-shift
state; at three further momentum points (one at $t=2$, two at $t=\frac94$) the quintics were registered before the level-two blocks were computed and agree
exactly. The systems were solved with msolve and Singular; the verification kit checks their output in exact arithmetic (the Gr\"obner-basis property,
the reduction of every equation to zero, the eliminants) but not that no solution is missing. In the sixth-order form the two-point system was not
solved (it exceeded our memory limit).

In all six level-one comparisons (three families, $t=2$ and $\frac94$) the values also agree state by state, not only as separate spectra: the
exact $I_3$ and $I_5$ blocks commute, and their mixed traces $\mathrm{tr}(I_3I_5)$, $\mathrm{tr}(I_3^2I_5)$, $\mathrm{tr}(I_3I_5^2)$ equal the corresponding sums over the
operator's two states, identically in the momenta for Solutions~1 and~3 and at two rational momentum points for Solution~2; the crossed pairing fails.

\section{Boundary interaction}\label{sec:boundary}
Under the doubling trick for Neumann boundary conditions (image charges) the bulk screenings $V_\pm$ correspond to the boundary operators
$B_\pm=\exp\bigl(\tfrac12(\pm\kappa X_B+\beta\phi_B)\bigr)$. Here $\phi_B$ is the Coulomb-gas boson of $\Vir_N$: intrinsically $B_\pm=e^{\pm(\kappa/2)X_B}\psi_B$, with
$\psi_B$ the $(2,1)$, $(3,1)$, $(1,2)$ degenerate boundary field of $\Vir_N$ for Solutions~1, 2, 3. First-order conservation of the boundary-state condition
$(I_s-\bar I_s)|B\rangle=0$ \cite{LVZ-paperclip} (with $I_s$, $\bar I_s$ the right- and left-moving charges of spin $s$) under $g\int(B_++B_-)$ is
equivalent, by the standard doubling argument (Neumann conditions for $X$ and $\phi$, closed boundary, first order in $g$), to the chiral screening
condition. As a check of conventions, the printed paperclip density $W_4^{\rm (sym)}$ of \cite[(71)]{LVZ-paperclip} satisfies this residue condition with the
two hairpin exponentials of \cite[(58)]{LVZ-paperclip} and their reflections $X\to-X$. The Virasoro screening $e^{p\phi}$ (of dimension 1) is bulk structure, not a boundary
perturbation. The boundary dimensions, equal to the conformal weights $\Delta=(\kappa^2+\beta^2)/2-\beta\rho$ of the pairs $V_\pm$ in the table of
Section~\ref{sec:screen}, are
\[
\Delta_1=\frac{t-1}{2(t+1)},\qquad \Delta_2=\frac{t-3}{2(t+1)},\qquad \Delta_3=\frac{t+3}{2(t-1)}\quad\Bigl(\text{dual pair: }\frac{2(t-2)}{t+1}\Bigr),
\]
so $0<\Delta<1$ for Solution~1 at $t>1$ or $t<-3$, Solution~2 at $t>3$ or $t<-5$, Solution~3 at $t>5$ or $t<-3$, and the dual pair at $2<t<5$. In these windows the charges of each family that commute with its screening pair (checked symbolically for $I_3$, $I_5$ and at sample fibres for $I_7$, $I_9$) are
conserved, at first order in $g$, by a relevant boundary perturbation of the Neumann condition; for Solution~2, $\kappa^2=(3-t)/(t+1)<0$ throughout its window, so the
$X$-exponent is imaginary. Within $\mathrm{Heis}_X\otimes\Vir_N$ the pair singles out the family; in the full two-boson algebra a Virasoro screening is also
needed. The relation of this perturbation to a boundary condition of the $O(N)$ model, higher orders in $g$ and the infrared boundary state are not
established here.

\section{Open problems}\label{sec:open}
Possible future developments may include the spectral-level version of Theorem~\ref{thm:mellin} beyond Theorem~\ref{thm:spectral}: non-integer $a$ (where the
subdominant solution of the Gamma form has to be constructed first), $\sigma<0$ (where the branches, the global boundary conditions and the mapping of the
subdominant solutions remain to be analysed) and $\deg L=2$ (Solution~2, checked numerically at $t=2$); a closed form for the non-WKB terms of the Q-functions; excited states at higher levels than those tested, $I_5$ at level two, and a proof of the half-level rule
beyond the orders tested; a proof of the rank-drop
vanishing at all orders; a symbolic proof that the Solution~2 cells at $n<0$ are removable limits; the relation between our operators
and the opers of the affine algebras identified in Section~\ref{sec:screen}; the boundary condition of the $O(N)$ model corresponding to the perturbation of
Section~\ref{sec:boundary}, its infrared boundary state and its geometry in the two-boson target; and a single construction behind the three templates.

\paragraph{Acknowledgment of AI assistance.} This work used AI tools (Claude, Anthropic; Codex, OpenAI; Kimi, Moonshot AI; Qwen, Alibaba Cloud) extensively for computation, re-running
computations in separate sessions, literature checks and drafting. ChatGPT (OpenAI), DeepSeek and Gemini (Google) reviewed an earlier version, and Codex, Kimi and Qwen (run locally, including in the OpenClaw and Hermes Agent frameworks) reviewed drafts; every point taken from these reviews was checked before use. The author takes full responsibility for all contents. The computations reported here can be re-run from the
verification kit in the directory \nolinkurl{opers-2026-10} of the public repository
\url{https://github.com/evitchev/integrable-boundary-certificates}, release v1.2.8 (commit \texttt{016118d}; archived at \url{https://doi.org/10.5281/zenodo.23956243}); it re-runs each check with exact
comparison against the archived outputs, includes negative controls (deliberately altered inputs that must fail), and contains the Lean proofs cited above. Three kinds of computation are
not repeated but enter as archived data: the high-precision integrations of Section~\ref{sec:num} (the kit recomputes sample points), the
Singular and msolve runs of the excited-state systems (the kit verifies their output), and the kernel records at $i=4,5,6$ of the jump tower; the
certified tables of the earlier papers are inputs.

\appendix
\section{Proof of Theorem~\ref{thm:spectral}}\label{app:proof3}
\begingroup\emergencystretch=3em
Notation as in Theorem~\ref{thm:spectral}: $a\in\mathbb Z_{>0}$, $n=\sigma a$, $c=\sigma(a+1)$, $L(T)=T-r$, $P(T)=T^d+O(T^{d-2})$, $d\ge2$, $D=d+a$, $T=s-\theta$, and
$p=q_\Gamma/\sigma=(a+1)/(d+a)$, so that $0<p<1$ and $q_O=p\sigma/(1-p)$. As $x^{c/2}(T-r)x^{c/2}=x^c(T-r-\frac c2)$, the operator of \eqref{eq:three} and
the Gamma form at $E_\Gamma=-E$ are, with the same $E$,
\[
\mathcal L_O=P(T)-x^c\bigl(T-r-\tfrac c2\bigr)-Ex^n,\qquad \mathcal L_\Gamma=P(T)\,G_a(T-r)-x^c-Ex^n,
\]
with $G_a(T-r)=\sigma^a\prod_{i=0}^{a-1}(g+i-\theta/\sigma)$.
The multiplier $m(\nu)=\sigma^{\nu/\sigma}/\Gamma(g-\nu/\sigma)$ vanishes exactly on $\sigma g+\sigma\mathbb Z_{\ge0}$; the frozen exponents of $\mathcal L_\Gamma$
(the zeros of $G_a(s-\mu-r)$) are $\sigma g+\sigma i$, $0\le i<a$. Powers are principal unless stated otherwise. At $t=2$: $n=6$, $s=\frac52$, $c=9$,
$\sigma=3$, $r=0$, $d=4$, $D=6$, $p=\frac12$, $g=\frac13$, $\mathcal L_O=P(T)+x^9(\theta+2)-Ex^6$, $\mathcal L_\Gamma=P(T)(\theta-1)(\theta-4)-x^9-Ex^6$, frozen
lattice $1+3\mathbb Z$. The only result quoted without proof is (T) in Step~5.

\paragraph{Step 1 (kernel).} $H$ runs from $-\infty$ along the lower bank of $(-\infty,-1]$ ($\arg\tau=-\pi$), anticlockwise around $|\tau|=1$, and back
along the upper bank ($\arg\tau=\pi$): a Hankel contour, with the orientation for which Hankel's formula below holds with the factor $1/(2\pi i)$. Let $\mathcal G$ be the class of functions $\psi$ holomorphic on the sector $\Sigma=\{|\arg x|<\frac\pi\sigma+2\epsilon\}$ of the Riemann surface of $\log x$
($\epsilon>0$ small) with $|\psi(x)|\le C(1+|x|)^Be^{A|x|^{q_\Gamma}}$ on $\Sigma\cap\{|x|\ge\rho\}$ for every $\rho>0$ (constants depending on $\rho$). It
contains the monomials and is closed under multiplication by powers of $x$; holomorphy alone would not make the integral below converge. For $\psi\in\mathcal G$
and $h\in\mathbb C$, define
\[
K_h\psi(x)=\frac1{2\pi i}\int_H e^{\tau}\tau^{-h}\,\psi(X)\,d\tau,\qquad X=x(\sigma\tau)^{1/\sigma},\qquad K=K_g,\qquad |\arg x|<\epsilon .
\]
On $H$, $\arg X=\arg x+\frac1\sigma\arg\tau$ lies in $\Sigma$, and $|X|\ge\sigma^{1/\sigma}|x|$. Hankel's formula
$\frac1{2\pi i}\int_He^\tau\tau^{-z}d\tau=1/\Gamma(z)$ gives $K_hx^\mu=\sigma^{\mu/\sigma}x^\mu/\Gamma(h-\frac\mu\sigma)$, in particular $Kx^\mu=m(\mu)x^\mu$.

\paragraph{Step 2 (growth, convergence).} \emph{Lemma 1.} Every solution of $\mathcal L_\Gamma\psi=0$ is holomorphic on $\Sigma$, and
$|\theta^k\psi|\le Ce^{A|x|^{q_\Gamma}}$ there for $|x|\ge1$ and $k\le D$.
\emph{Proof.} $\mathcal L_\Gamma$ is, up to sign, monic of order $D$ in $\theta$, with coefficients holomorphic on the Riemann surface of $\log x$, so $\psi$
continues along all paths. Put $Y_k=x^{-kq_\Gamma}\theta^k\psi$ ($k<D$). Then $\theta Y_k=-kq_\Gamma Y_k+x^{q_\Gamma}Y_{k+1}$ for $k<D-1$, and
$\theta Y_{D-1}=-(D-1)q_\Gamma Y_{D-1}\pm x^{-(D-1)q_\Gamma}[(x^c+Ex^n)\psi-\sum_{k<D}p_k\theta^k\psi]$, where the $p_k$ are constants. Since
$c-(D-1)q_\Gamma=q_\Gamma$ and $n<c$, $\theta Y=MY$ with $\|M\|\le C_0|x|^{q_\Gamma}$, and on rays $\frac d{d\rho}|Y|\le C_0\rho^{q_\Gamma-1}|Y|$.
Integrating from the arc $|x|=1$ gives the bound. $\square$
\par
So $x^\nu\theta^k\psi\in\mathcal G$ for every solution $\psi$, $k\le D$ and $\nu\in\mathbb C$; these are the only functions to which $K$ is applied below. For
$\chi\in\mathcal G$, on the rays $\tau=ue^{\pm i\pi}$ of $H$ the integrand of $K_h\chi$ is at most
$Cu^{-\mathrm{Re}\,h}e^{\pi|\mathrm{Im}\,h|}\cdot{}$\allowbreak$e^{-u}e^{A|x|^{q_\Gamma}(\sigma u)^{p}}$, uniformly for $x$ in compacta; it is integrable
because $p<1$, i.e.\ because $d\ge2$. Two consequences follow.
(a) $K_h\psi$ is holomorphic, and $\theta K_h\psi=K_h\theta\psi$, since $\theta_x[\psi(x(\sigma\tau)^{1/\sigma})]=(\theta\psi)(X)$.
(b) Since $e^{\mathrm{Re}\,\tau}\le e^{-|\tau||\cos\alpha|}$ for $|\arg\tau|\ge\alpha$, $H$ may be replaced by any contour from $\infty e^{-i\alpha}$ to
$\infty e^{i\alpha}$, $\frac\pi2<\alpha<\pi$, that avoids $(-\infty,0]$ and crosses $(0,\infty)$ once.

\paragraph{Step 3 (intertwining).} \emph{Lemma 2.} For $\psi\in\mathcal G$ whose $\theta$-derivatives of order $\le a$ lie in $\mathcal G$ (in particular $\psi=\theta^k\psi_0$ with $\mathcal L_\Gamma\psi_0=0$ and $k\le d$):
(i) $K_{h-1}\psi=K_h[(h-1-\frac\theta\sigma)\psi]$;
(ii) $K[x^\sigma\psi]=x^\sigma\,(T-r-\frac c2)\,K\psi$;
(iii) $K\psi=x^nK[x^{-n}G_a(T-r)\psi]$.
\emph{Proof.}
(i) $\int_H\frac d{d\tau}[e^\tau\tau^{1-h}\psi(X)]d\tau=0$, the end terms vanishing by Step~2. With
$\tau\frac d{d\tau}\psi(X)=\frac1\sigma(\theta\psi)(X)$ this reads $K_{h-1}\psi+(1-h)K_h\psi+\frac1\sigma K_h\theta\psi=0$.
(ii) $X^\sigma=\sigma\tau x^\sigma$, so $K[x^\sigma\psi]=\sigma x^\sigma K_{g-1}\psi=x^\sigma K[(\sigma g-\sigma-\theta)\psi]$ by (i), and
$\sigma g-\sigma=s-r-\frac c2$.
(iii) $X^{-n}=x^{-n}(\sigma\tau)^{-a}$, so $x^nK[x^{-n}\chi]=\sigma^{-a}K_{g+a}\chi$; and $K_g\psi=K_{g+a}[\prod_{i=0}^{a-1}(g+i-\frac\theta\sigma)\psi]$ by (i)
at $h=g+1,\dots,g+a$. $\square$
\par
\emph{Proposition A.1.} $\mathcal L_OK=x^nKx^{-n}\mathcal L_\Gamma$ on such $\psi$; so $\mathcal L_\Gamma\psi=0$ implies $\mathcal L_OK\psi=0$.
\emph{Proof.} $P(T)$ commutes with $K$. By (iii), $P(T)K\psi=x^nK[x^{-n}P(T)G_a(T-r)\psi]$; by (ii), $x^c(T-r-\frac c2)K\psi=x^nK[x^\sigma\psi]=x^nK[x^{-n}x^c\psi]$;
and $Ex^nK\psi=x^nK[x^{-n}Ex^n\psi]$. $\square$
On monomials this is $m(\mu+\sigma)/m(\mu)=s-\mu-r-\frac c2$ and $m(\mu)/m(\mu-n)=G_a(s-\mu-r)$ (at $t=2$: $-(\mu+2)$ and $(\mu-1)(\mu-4)$). Both were also
checked symbolically in $a,\mu,r,s$, and $Kx^\mu$ by quadrature.

\paragraph{Step 4 (Frobenius solutions).} $\mathcal L_\Gamma$ has indicial polynomial $I(\mu)=P(s-\mu)\,G_a(s-\mu-r)$ and, up to sign, the recurrence
$I(\mu)c_\mu=c_{\mu-c}+Ec_{\mu-n}$; its steps lie in $\sigma\{ia+l(a+1):i,l\ge0\}\subset\{0\}\cup[\sigma a,\infty)$.
By (H), $I(\theta_j+\sigma k)\ne0$ for $k\ge1$. This gives unique $\psi_j=x^{\theta_j}\sum_kc_kx^{\sigma k}$ with $c_0=1$.
The series of a frozen exponent $\sigma g+\sigma i$ runs over $\sigma g+\sigma i+\sigma\{ia+l(a+1)\}$; it meets no dynamical exponent by (H), and no other
frozen exponent, since those differ from it by $\sigma j$ with $0<|j|<a$. At the frozen exponents above it the recurrence reads $0=0$, and we set those
coefficients to zero. This gives $a$ frozen solutions without logarithms, and together with the $\psi_j$ a basis.
\par
Likewise $\mathcal L_O$, with $P(s-\mu)a_\mu=(s-\mu-r+\frac c2)a_{\mu-c}+Ea_{\mu-n}$, has unique Frobenius solutions $\phi_j=x^{\theta_j}(1+\dots)$.
\par
\emph{Lemma 3.} $K\psi_j=m(\theta_j)\phi_j$, and $K$ annihilates the frozen solutions.
\emph{Proof.} From $|I(\theta_j+\sigma k)|\ge\kappa(k+1)^D$ for large $k$, induction gives $\sum|c_k||x|^{\sigma k}\le Ce^{B|x|^{q_\Gamma}}$. On $H$
the phases of $X^{\theta_j+\sigma k}$ are bounded. By Step~2 ($p<1$), $K$ then acts termwise:
$K\psi_j=\sum_kc_km(\theta_j+\sigma k)x^{\theta_j+\sigma k}$. This solves $\mathcal L_O$ (Proposition~A.1), is $x^{\theta_j}$ times a convergent series in
$x^\sigma$, and has leading coefficient $m(\theta_j)\ne0$ (by (H)); by Frobenius uniqueness it equals $m(\theta_j)\phi_j$. The exponents of the frozen solutions
lie in $\sigma g+\sigma\mathbb Z_{\ge0}$, where $m=0$. $\square$
(H) is used only in this step: it gives logarithm-free, unique Frobenius solutions, and $m(\theta_j)\ne0$.

\paragraph{Step 5 (subdominant solutions).} \emph{Formal structure.} With the leading balance $\theta\sim\lambda x^q$: for $\mathcal L_O$, $q=q_O$ and
$\lambda[(-1)^d\lambda^{d-1}+1]=0$, so $\lambda\in\{0\}\cup\{-e^{2\pi ik/(d-1)}\}$; for $\mathcal L_\Gamma$, $q=q_\Gamma$ and $(-\lambda)^D=1$. In both cases the
recessive mode $\lambda=-1$ is the only one with $\mathrm{Re}\,\lambda=-1$; another real part may be shared by more than two modes (for $\mathcal L_O$ at $d=5$,
the modes $0,\pm i$ share real part $0$), which the uniqueness argument below allows. Conjugating by
$x^\beta e^{-x^q/q}$ and expanding, the subleading terms of the phase come from the subleading $\theta$-degrees of $P(T)$ and $G_a(T-r)$ and from the shift
$r+\frac c2$, each lowering the power by $q$ (the first gives the $\beta\log x$ term, which fixes $\beta=\beta_O$, $\beta_\Gamma$ as stated; here the absence of a $T^{d-1}$ term in $P$ is used: for
$P=T^d+BT^{d-1}+\dots$ the two powers shift by $B/(d-1)$ and $B/D$, the exponent identity of Proposition~A.2 still holds, and $\omega$ is unchanged, while a
leading coefficient $\ne1$ already moves the roots $\lambda$ below), and from the
$Ex^n$ term, which enters at $x^{n-(d-1)q_O}=x^{-\sigma}$ for $\mathcal L_O$ and at $x^{n-(D-1)q_\Gamma}=x^{\sigma(p-1)}$ for $\mathcal L_\Gamma$, both negative
powers. So the phase is $-x^q/q+\beta\log x+o(1)$, and $E$ enters neither the exponential nor $\beta$ (at $t=2$, $\beta_O=-2$ and $\beta_\Gamma=-\frac54$).
The $\lambda=0$ mode of $\mathcal L_O$ has no exponential part at all: with $\rho_0=s-r-\frac c2$, the ansatz
$\psi=\sum_{k\ge0}b_kx^{\rho_0-k\sigma}$ gives $k\sigma\,b_k=P(s-\mu-c)b_{k-a-1}-Eb_{k-1}$ at $\mu=\rho_0-k\sigma$ (coefficients of negative index zero), and
$k\sigma\ne0$ for $k\ge1$, so it is a formal power series in $x^{-\sigma}$ times $x^{\rho_0}$, unique with $b_0=1$.
\par
\emph{(T) (quoted and specialised).}
We use Balser~\cite[Theorems~42(d) and~44, pp.~129 and~138]{Balser}.
Put $M=\mathrm{lcm}(d-1,D)$ and $\xi=x^{\sigma/M}$ on the Riemann surface of $\log x$. Then $x^n=\xi^{Ma}$, $x^c=\xi^{M(a+1)}$,
$x^{q_O}=\xi^{M(a+1)/(d-1)}$, $x^{q_\Gamma}=\xi^{M(a+1)/D}$ and $\theta=\frac\sigma M\xi\partial_\xi$, with integral exponents for every real $\sigma>0$. After
putting $Z_j=x^{-jq}\theta^j\psi$ the first-order systems in $\xi$ have convergent Laurent coefficients and Poincaré rank $Mq/\sigma$ at $\infty$, with pairwise
distinct leading eigenvalues. By the formal structure above, every formal solution has exponential part either identically zero or exactly $\lambda x^q/q$:
there is only one exponential level, and no further ramification is needed. (T) is used in two forms. (a) Balser's summed formal transformation on a sector
around $\arg\zeta=0$, $\zeta=x^q$, multiplied by the diagonal elementary solutions, supplies a fundamental system with the stated asymptotics on a sector
containing $\arg x=0$. (b) For the recessive column alone ($\lambda_0=-1$): every difference $\lambda_0-\lambda_j$ with another root above, including
$\lambda=0$ for $\mathcal L_O$, has negative real part, so the singular directions $\arg\zeta=-\arg(\lambda_0-\lambda_j)$ of that column all lie outside
$|\arg\zeta|\le\frac\pi2$, and the summed column is a solution with the recessive asymptotics uniformly on $|\arg\zeta|\le\gamma$ for every $\gamma<\frac\pi2$.
(For the full transformation, differences between two other roots can have directions inside that half-plane, so (b) is not a consequence of (a).)
\par
\emph{Lemma 4.} There is at most one solution of $\mathcal L_O$ with $x^{\beta_O}e^{-x^{q_O}/q_O}(1+o(1))$ as $x\to+\infty$, and at most one $y_\Gamma$ of
$\mathcal L_\Gamma$ with $x^{\beta_\Gamma}e^{-x^{q_\Gamma}/q_\Gamma}(1+o(1))$. Moreover $y_\Gamma=X^{\beta_\Gamma}e^{-\zeta/q_\Gamma}(1+\varepsilon)$, $\zeta=X^{q_\Gamma}$,
with $\varepsilon\to0$ uniformly in $|\arg\zeta|\le\gamma$, for each $\gamma<\frac\pi2$.
\emph{Proof.}
Expand the difference of two normalised recessive solutions in a fundamental system supplied by (T)(a), a finite sum of modes
$c_jx^{\beta_j}e^{\lambda_jx^q/q}(1+o(1))$ (for the algebraic mode of $\mathcal L_O$, $\lambda=0$ and $\beta=\rho_0$). Group the modes by $\mathrm{Re}\,\lambda_j$
(a group may have more than two members, e.g.\ $\{0,\pm i\}$ for $\mathcal L_O$ at $d=5$), and within the group of largest real part take the modes whose
$\mathrm{Re}\,\beta_j$ is largest. Dividing the difference by $e^{(\mathrm{Re}\,\lambda)x^q/q}x^{\mathrm{Re}\,\beta}$ leaves, with $z=x^q$,
$\sum_jc_jz^{ib_j}e^{i\omega_jz/q}=o(1)$ with pairwise distinct real $\omega_j$. The mean of its squared modulus over $1\le z\le R$ tends to $\sum_j|c_j|^2$,
because for $j\ne l$ an integration by parts gives $\frac1R\int_1^Rz^{i(b_j-b_l)}e^{i(\omega_j-\omega_l)z/q}dz=O((1+\log R)/R)$ (this needs only $q>0$). So these
$c_j$ vanish. Return to the original expansion and repeat, first for the smaller powers in the group and then for the groups of smaller real part; the
prescribed leading coefficient finally removes the recessive mode. On each closed sector
$|\arg\zeta|\le\gamma<\pi/2$, (T)(b) supplies a solution with the required recessive asymptotics; uniqueness on the positive real ray identifies it with $y_\Gamma$, whose
existence it also gives. $\square$
\par
\emph{Proposition A.2.} $Ky_\Gamma=\omega x^{\beta_O}e^{-x^{q_O}/q_O}(1+o(1))$ with $\omega=\sigma^{g-1/2}(2\pi(1-p))^{-1/2}$; hence $Ky_\Gamma=\omega y_O$, and the
normalised $y_O$ exists.
\emph{Proof.} Fix $x>0$ and put $\tau_*=x^{q_O}/\sigma$, $\tau=\tau_*v$. Since $q_\Gamma=q_O(1-p)$ and $q_\Gamma=\sigma p$,
\[
\tau-\frac{X^{q_\Gamma}}{q_\Gamma}=\tau_*h(v),\qquad h(v)=v-\frac{v^p}p,\qquad \tau_*h(1)=-\frac{x^{q_O}}{q_O},\qquad h'(1)=0,\quad h''(1)=1-p .
\]
\emph{Contour.} Take the vertical line $v=1+iy$, $y\in\mathbb R$. On it $|\tau|\ge\tau_*$, $|\arg\tau|<\frac\pi2$, and $\arg\zeta=p\arg\tau\in(-\frac{p\pi}2,\frac{p\pi}2)$.
Fix $\phi\in(\frac\pi2,\frac\pi{2p})\cap(\frac\pi2,\pi)$. On arcs $|\tau|=R$ with $\frac\pi2\le|\arg\tau|\le\phi$, $\mathrm{Re}\,\tau\le0$ and the asymptotics
of Lemma~4 apply ($|\arg\zeta|\le p\phi<\frac\pi2$), so the integrand is at most $R^Ce^{-A R^p\cos(p\phi)}$; on $\phi\le|\arg\tau|\le\pi$ the bound of Step~2 gives
$e^{R\cos\phi+A'R^p}$. Both arc contributions vanish as $R\to\infty$, so the line may replace $H$.
\emph{Descent.} With $y=\tan u$, $|u|<\frac\pi2$: $\mathrm{Re}\,h(1+iy)-h(1)=-\mathcal R(y)/p$, $\mathcal R(y)=\cos(pu)/\cos(u)^p-1$. Strict concavity of $\log\cos$ gives
$\log\cos(pu)>p\log\cos u$ for $u\ne0$, so $\mathcal R>0$ for $y\ne0$; moreover $\mathcal R=\frac{p(1-p)}2y^2+O(y^4)$ and $\mathcal R\ge\cos(\frac{p\pi}2)|y|^p-1$,
so $\mathcal R\ge c_p\min(y^2,|y|^p)$ with $c_p>0$.
\emph{Branches.} On the line $|\arg X|<\frac\pi{2\sigma}$ and $|X|\ge x(\sigma\tau_*)^{1/\sigma}\to\infty$, so all branches are consistent.
\emph{Integral.} With $X^{\beta_\Gamma}=x^{\beta_\Gamma}(\sigma\tau)^{\beta_\Gamma/\sigma}$ and $\kappa=\beta_\Gamma/\sigma-g$,
\[
Ky_\Gamma(x)=\frac{\tau_*^{1+\kappa}\sigma^{\beta_\Gamma/\sigma}}{2\pi i}\,x^{\beta_\Gamma}e^{\tau_*h(1)}\int_{1-i\infty}^{1+i\infty}e^{\tau_*(h(v)-h(1))}v^{\kappa}(1+\varepsilon)\,dv .
\]
\emph{Main term and error.} Split $|y|\le\delta$ from $|y|>\delta$. Inside, $h(1+iy)-h(1)=-\frac{1-p}2y^2+O(|y|^3)$, which gives
$i\sqrt{2\pi/((1-p)\tau_*)}\,(1+O(\tau_*^{-1/2}))$; outside, the descent bound gives $O(e^{-c\tau_*\min(\delta^2,\delta^p)})$ times a polynomial; and the $\varepsilon$
part is $O(\eta\,\tau_*^{-1/2})$, with $\eta=\sup|\varepsilon|$ on the line, $\eta\to0$ by Lemma~4.
\par
Therefore $Ky_\Gamma=\sigma^{g-1/2}(2\pi(1-p))^{-1/2}\,x^{\beta_\Gamma(1+q_O/\sigma)+q_O/2-gq_O}e^{-x^{q_O}/q_O}(1+o(1))$. The exponent equals $\beta_O$ (an identity in
$a,d,s,r,\sigma$), and $(1-p)^{-1}=(d+a)/(d-1)$, which gives $\omega$ as stated (at $t=2$, $3^{-1/6}\pi^{-1/2}$). Since $Ky_\Gamma$ solves $\mathcal L_O$,
Lemma~4 gives $Ky_\Gamma=\omega y_O$. $\square$

\paragraph{Step 6 (assembly).} Write $y_\Gamma=\sum_jQ^\Gamma_j\psi_j+\sum_if_i\psi^{\rm fr}_i$ (frozen solutions $\psi^{\rm fr}_i$), where $Q^\Gamma_j$ is taken at
$E_\Gamma=-E$. By Lemma~3 and Proposition~A.2, $\omega y_O=Ky_\Gamma=\sum_jm(\theta_j)Q^\Gamma_j\phi_j$. Comparing with $y_O=\sum_jQ^O_j\phi_j$ gives
$Q^O_j(E)=\frac{m(\theta_j)}{\omega}Q^\Gamma_j(-E)$ for all $E\in\mathbb C$. $E$ enters neither $K$ nor the leading asymptotics, so $\omega$ is
independent of $E$ and $j$. \hfill$\blacksquare$

\emph{Scope.} All steps are proved here except (T), which is quoted in the two forms (a), (b) of Step~5. (T) is used for the existence and uniqueness of the normalised subdominant solutions, which the
definition of the $Q_j$ already presupposes, and for the sectorial asymptotics of $y_\Gamma$. The checks of Section~\ref{sec:num} are not used.
\par\endgroup

\section*{Declaration of generative AI and AI-assisted technologies in the manuscript preparation process}
During the preparation of this work, the author used Claude (Anthropic), Codex (OpenAI), Kimi (Moonshot AI) and Qwen (Alibaba Cloud) in order to carry out and re-run computations in
separate sessions, check the literature and draft the text, and ChatGPT (OpenAI), DeepSeek and Gemini (Google) to review an earlier version. After using these tools, the author reviewed and edited the content as needed and takes full
responsibility for the content of the published article. Their use in the research itself is described in the paragraph ``Acknowledgment of AI
assistance'' of Section~\ref{sec:open}.

\section*{Declaration of competing interest}
The author declares no known competing financial interests or personal relationships that could have appeared to influence the work
reported in this paper.

\section*{Data availability}
The computations can be re-run from the verification kit in the directory \nolinkurl{opers-2026-10} of
\url{https://github.com/evitchev/integrable-boundary-certificates}, release v1.2.8 (commit \texttt{016118d}), archived at \url{https://doi.org/10.5281/zenodo.23956243}.

\end{document}